\documentclass[sigplan,nonacm]{acmart}
\usepackage{array}
\usepackage{pifont}
\title[RIHA]{RIHA: An RRAM-in-HBM Architecture for Capacity and Bandwidth Scaling in Long-Context LLM Inference}
\author{Haoran Wang}
\affiliation{\institution{KAUST}\city{Thuwal}\country{Saudi Arabia}}
\email{haoran.wang@kaust.edu.sa}
\author{Jie Ren}\authornote{Corresponding authors.}
\affiliation{\institution{KAUST}\city{Thuwal}\country{Saudi Arabia}}
\email{jie.ren@kaust.edu.sa}
\author{Nazek El-Atab}\authornotemark[1]
\affiliation{\institution{KAUST}\city{Thuwal}\country{Saudi Arabia}}
\email{nazek.elatab@kaust.edu.sa}
\begin{document}
\begin{abstract}
Large language model (LLM) inference serves ever longer contexts. In decoding, every new token reads all weights and the keys and values of all earlier tokens, the KV cache. As the KV cache grows, the HBM stacks first run out of capacity for more requests (the capacity wall), and the requests that fit cannot be read fast enough (the bandwidth wall). Between the two walls, the throughput rises little, so the added capacity must also compute. Existing designs cross only one wall, replace the GPU or the DRAM cells, or add a device next to the GPU. We observe that the back end of line (BEOL) of every HBM die holds only wiring, while RRAM crossbars are BEOL-compatible. We therefore propose RIHA, an RRAM-in-HBM architecture that integrates RRAM monolithically on the Base die and on the DRAM dies, without changing the GPU or the stack height. The RRAM stores the KV cache and computes attention in place. A cluster of arrays shares multiply-accumulate units under the arrays, so one read serves all query heads of a group and the arrays are only read. The GPU drives the RRAM with six commands, and the runtime fills it with the data used least per read, including the routed experts of MoE models. On an NVIDIA B200 GPU with eight HBM3E stacks and a logic-process Base die as in AttAcc and Duplex, RIHA raises the capacity per stack from 24~GiB to 50~GiB and the decoding throughput of GPT-3 175B, Llama-3-70B and Qwen3-235B to 4.1–5.3× that of the B200 at 21\%–42\% of the energy per token, 2.7–3.5× that of Duplex. With the parameters of fabricated crosspoint memories it reaches 2.7–4.2×, and on a Rubin GPU with HBM4 2.3–4.2×, while added capacity alone gives only 1.1–1.3×. On public request traces, a cell needs at most 1.1×10\textsuperscript{7} writes in five years.
\end{abstract}
\maketitle

\section{Introduction}

LLM serving handles ever longer contexts, up to hundreds of thousands of tokens. In decoding, every new token reads all weights and, in every layer, attends to the keys (K) and values (V) of all earlier tokens, the KV cache. A decoding step thus reads the weights and the KV caches of all requests from the HBM and computes little, so the HBM sets both the speed and the number of requests served at once.

Two limits of the HBM stacks decide the decoding throughput on long contexts. The first is the \textbf{capacity wall}~\cite{shyla}. For Llama-3-70B at 128K, the eight HBM3E stacks of an NVIDIA B200 GPU hold, after the weights, the KV caches of only 6 requests. The second is the \textbf{bandwidth wall}~\cite{rogers}. Each added request adds the read of its KV to every step. With unlimited capacity, 10 requests would fit in a time per token of 50~ms, but each step would take 1.4× as long, so the throughput would rise only 1.17×.

Our key insight is that \textbf{the added capacity must also compute}. If attention runs where the KV cache is stored, which we call in-place computing, each array added for KV also adds bandwidth, and both walls are crossed together.

Existing designs cross only one wall or change other parts of the system (\mbox{Figure}~1). PIM in the DRAM dies~\cite{attacc,neupims,hbmpim} computes where the KV cache is, but its units take DRAM area. Near-memory processing on the Base die~\cite{duplex,amma} keeps the capacity but still reads all KV out of DRAM in every step. High-bandwidth flash~\cite{hbf} adds capacity that does not compute. REPA~\cite{repa}, a ReRAM PIM device, computes in place but takes stack sites of its own. NOVA~\cite{nova} and Stratum~\cite{stratum} add both capacity and bandwidth with a new DRAM process, and SHyLA~\cite{shyla} by replacing the GPU.

\begin{figure*}[t]
\centering
\includegraphics[width=\textwidth]{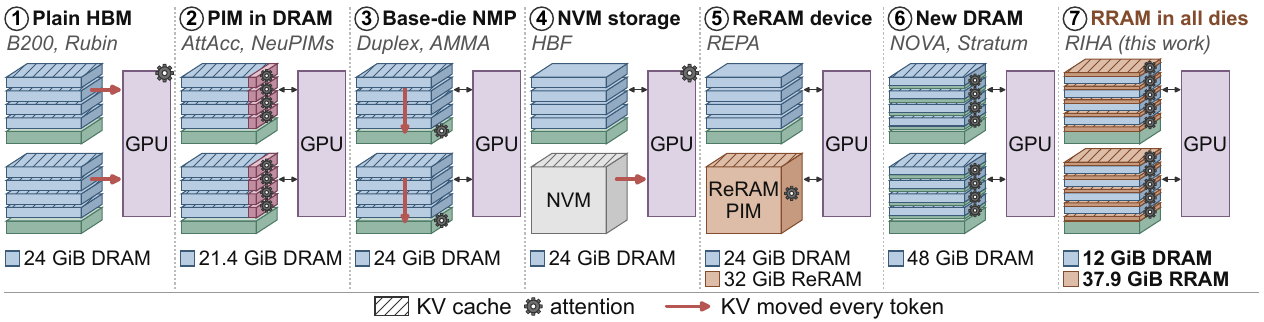}
\Description{Where the KV cache is stored (hatched) and attention computed (gear), for one GPU and two stack sites; \ding{178} is RIHA. Red arrows move all KV in every step.}
\caption{Where the KV cache is stored (hatched) and attention computed (gear), for one GPU and two stack sites; \ding{178} is RIHA. Red arrows move all KV in every step. Colours in all figures: GPU purple, DRAM blue, RRAM orange, Base die and CMOS green, compute units in DRAM pink, partial sums yellow, KV movement and writes red.}
\label{fig:1}
\end{figure*}

Our starting point is an idle place in the stack. The back end of line (BEOL) of every HBM die holds only wiring, and RRAM crossbars need no transistors, so they can be built on this wiring without changing the stack height. We therefore propose RIHA, an RRAM-in-HBM Architecture with two RRAM tiers. Five RRAM layers sit on the Base die, and two layers on every DRAM die replace 16 of the 32 data subarrays of each bank. A stack then holds 50~GiB instead of 24~GiB, 12~GiB of it DRAM. The KV cache goes into the RRAM, and the DRAM keeps the data that is written often.

In-place computing pays off only if it uses less energy than reading the data out (C1), its writes stay within the lifetime of the device (C2), and its current and heat stay within their limits (C3). Inside the stack and under GQA, the approach of REPA meets none of them (§3.3). In RIHA, a cluster of arrays shares multiply-accumulate (MAC) units in the silicon under them (\textbf{Cluster-MAC}), so each element is read once for all query heads of its group (C1), and a cell is written only when its KV is stored (C2). Each array reads one block at a time, and the duty cycle drops when a stack would exceed its power limit (C3). Two other placements of the partial sums serve as contrast (\mbox{Figure}~6). \textbf{Row-SRAM} keeps them in SRAM at each row end, so every query head reads K again, and it fails when reads are slow. \textbf{Array-Logic} writes them back as REPA does, which needs three orders of magnitude more endurance than arrays have shown.

The GPU drives the tiers with six commands, which the Base die expands into block operations (§6). The runtime fills the tiers with the data used least per read, including MoE experts, gives each array at most one block per stage, and writes new KV only while the arrays are idle.

We compare RIHA with the B200, AttAcc~\cite{attacc}, REPA and Duplex~\cite{duplex}, and with DRAM stacks of 16 dies. With device parameters projected for scaled RRAM, RIHA achieves 5.13×, 4.12× and 4.87× the throughput of the B200 at the longest context of GPT-3 175B, Llama-3-70B and Qwen3-235B, at 21\%, 35\% and 30\% of its energy per token, and 2.7–3.5× that of Duplex. It reaches 2.7–4.2× with the parameters of fabricated crosspoint memories, 2.8–5.7× on agentic coding sessions and 2.3–4.6× on the H100, A100 and Rubin.

We make the following contributions.

\begin{itemize}
\item RIHA, which integrates RRAM monolithically in the BEOL of the Base die and the DRAM dies as capacity that computes, with its layers, subarrays and clusters chosen by a design-space exploration (§4, §8.6).
\item In-place computing with read-only arrays, whose MAC units we synthesize from RTL (§5).
\item A hardware/software interface of six commands and a runtime with \textbf{Reuse-Matched Placement}, \textbf{Stage-Striped Placement} and \textbf{Shadow Writes} (§6).
\item An evaluation with projected and fab-backed devices, on public request traces and in accuracy, against existing designs and iso-capacity DRAM stacks (§8).
\end{itemize}

\section{Background}

\subsection{Decoding and the KV Cache}

In decoding, each token passes through L decoder layers, each with attention followed by fully connected (FC) layers. Every new token adds one row to K and one to V of each head. One KV head performs two matrix-vector products per step (\mbox{Figure}~2(a)). The query q forms a dot product with every row of K, softmax turns the scores into weights s, and the rows of V are summed with the weights s. Each product takes T × 128 MACs for T cached tokens. In grouped-query attention (GQA)~\cite{gqa}, G query heads share one KV head, with G = 1 (MHA) for GPT-3 175B, 8 for Llama-3-70B and 16 for Qwen3-235B. Read out, one element serves G query heads, and in place, it takes G MACs. All systems use 8-bit weights and KV (FP8 on the GPU, INT8 in RRAM)~\cite{attacc}, the KV with group-wise quantization~\cite{tokenstack,kivi}.

\subsection{The HBM Stack}

An HBM stack is a Base die under DRAM dies, connected by TSVs. An NVIDIA B200 GPU~\cite{b200} has eight HBM3E stacks of 8 DRAM dies, each of 24~GiB and 1~TB/s. As AttAcc~\cite{attacc} and Duplex~\cite{duplex} do, we assume a logic-process Base die, as in HBM4~\cite{hbm4isscc}. Reading a bit from a DRAM cell to the GPU costs 3.59~pJ, 3.29~pJ of it up to the Base die (\mbox{Figure}~2(b)), following AttAcc with the energy of FGDRAM~\cite{fgdram}.

\subsection{BEOL RRAM and Digital PIM}

An RRAM cell is a resistive switching layer in series with a two-terminal selector (1S1R) at the crossing of two wires (\mbox{Figure}~2(c)). It needs no transistor, so it can be built in the BEOL~\cite{racer}. Multi-layer crossbars with the periphery under the arrays exist in silicon~\cite{isscc13,fast}, and RRAM has been integrated monolithically on foundry CMOS~\cite{m3dlime}. We use only two resistance states, so a read is an exact binary decision without the converters of analog PIM~\cite{isaac}. Digital PIM falls into three classes by where an operation ends (\mbox{Figure}~6). Stateful logic chains NOR~\cite{magic} into arithmetic in the array~\cite{floatpim,repa}, and every step writes a cell~\cite{endurance}. Sense-amplifier logic reads several cells against two references to obtain OR and AND~\cite{pinatubo,scouting} but writes the result back, as Array-Logic does. CMOS computing after the read, as in Cluster-MAC and Row-SRAM, leaves the array read-only~\cite{dircrag,rexpert,chime}.

\begin{figure}[tb]
\centering
\includegraphics[width=\columnwidth]{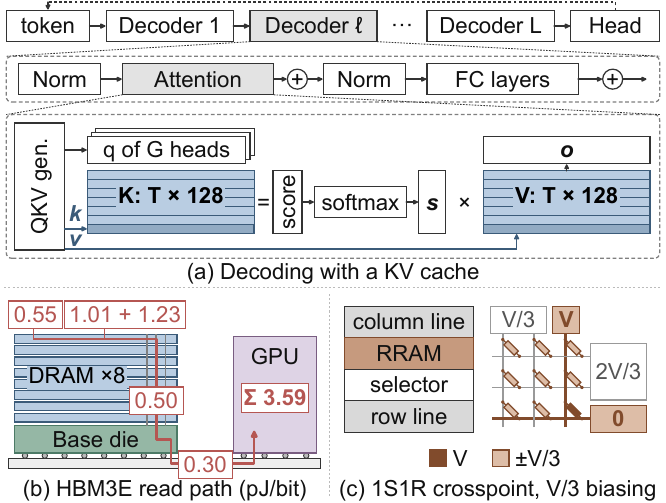}
\Description{Background.}
\caption{Background. (a) Decoding with a KV cache. (b) Energy of a DRAM bit read to the GPU. (c) The layers of a 1S1R cell and V/3 biasing in its array.}
\label{fig:2}
\end{figure}

\section{Motivation}

\subsection{Two Walls}

\mbox{Figure}~3(a) compares, at each context length, the batch that the capacity of the B200 allows (the capacity wall) with the batch that a time per output token (TPOT) of 50~ms allows with unlimited capacity (the bandwidth wall). From 8K on, all three models hit the capacity wall first. The bandwidth wall lies 1.6–2.2× further out in batch, but reaching it raises the throughput by only 1.1–1.3×, because attention already takes 51\%–64\% of a step at the capacity limit (\mbox{Figure}~3(c)) and every added request lengthens the step. On Llama-3-70B at 128K (\mbox{Figure}~3(b)), added capacity raises the TPOT from 34.0~ms at 6 requests to 48.4~ms at 10, for 1.17× the throughput. In RIHA, each array computes on the KV it stores, so more requests engage more arrays, and the TPOT stays at 19.1~ms for 13 requests and 20.6~ms for 15.

\begin{figure}[tb]
\centering
\includegraphics[width=\columnwidth]{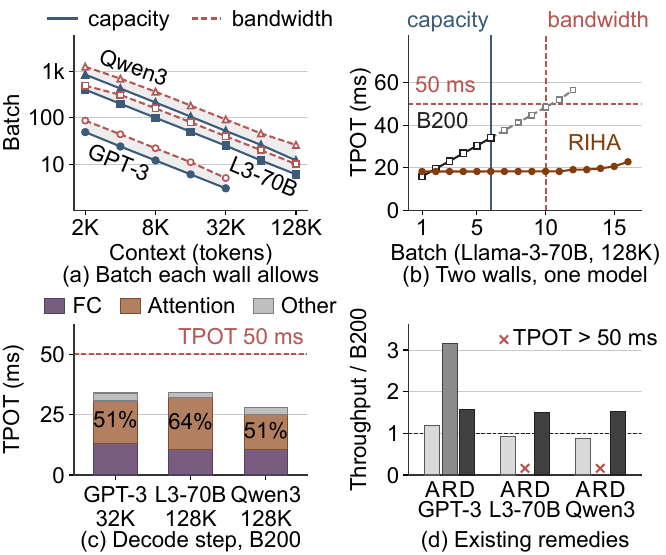}
\Description{The two walls on the B200, with a TPOT limit of 50~ms (×: exceeded).}
\caption{The two walls on the B200, with a TPOT limit of 50~ms (×: exceeded). (b) shows Llama-3-70B at 128K, dashed with added capacity, and (d) AttAcc (A), REPA (R) and Duplex (D) at the longest context.}
\label{fig:3}
\end{figure}

\subsection{Gaps in Existing Designs}

\mbox{Figure}~3(d) gives the throughput of existing designs. AttAcc keeps the KV cache in DRAM with 10.84\% less capacity. It reaches 1.2–1.3× on GPT-3 175B but only 0.8–1.2× on the two GQA models, because each KV head computes once per query head. Duplex computes on the Base die at 4× the bandwidth and the same capacity, which gives 1.4–1.6×, but by reading all KV out of DRAM it exceeds the stack power limit at six of nine points (§7). REPA reaches 3.0–3.2× on GPT-3 175B, but it needs eight extra stack sites per GPU, and its NOR MACs take 57~ms per token under GQA-8.

\subsection{Three Conditions for In-Place Computing}

Done as in REPA, in-place computing in the stack meets none of the three conditions under GQA. C1 is energy. Reading a bit to the GPU costs 3.59~pJ from DRAM, 3.08~pJ from RRAM on a DRAM die and 1.33~pJ from RRAM on the Base die, and the GPU then spends 4.14~pJ per MAC under MHA and 0.69~pJ at G = 16~\cite{attacc}. An in-place MAC must therefore cost less than 8 × 1.33~pJ ÷ G plus this energy, which is 14.8~pJ under MHA and only 1.36~pJ at G = 16. A pure-NOR FP16 MAC takes 688 writes and costs 28~pJ with our device, more than reading out at any G (\mbox{Figure}~4(a)). C2 is lifetime. The 688 writes fall on the scratch columns of each row (\mbox{Figure}~4(b)), so at REPA's 20 steps per second, a device with an endurance of 10\textsuperscript{12} lasts 9.2 years under MHA but only 14 months under GQA-8. C3 is current and heat. Every active row draws current from the same column line~\cite{racer} (\mbox{Figure}~4(c)). With every row active, a stack would dissipate over 1~kW against an allowed 34.2~W (\mbox{Figure}~4(d)). RIHA meets C3 with block activation and duty cycling (§4).

\begin{figure}[tb]
\centering
\includegraphics[width=\columnwidth]{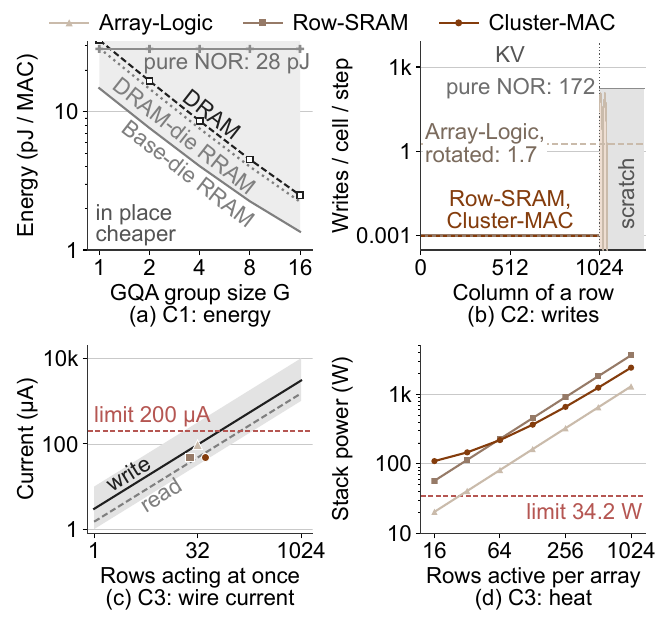}
\Description{The three conditions (key: the placements of §5).}
\caption{The three conditions (key: the placements of §5). (a) Energy per MAC. (b) Writes per step to each column of a row (MHA). (c) Column-line current against active rows. (d) Stack power with all arrays computing.}
\label{fig:4}
\end{figure}

\section{System Architecture and Three Uses}

One GPU has eight stacks (\mbox{Figure}~5(a)). In each stack, the Base die carries a tier of 5 RRAM layers, and each of the 8 DRAM dies a tier of 2 layers (\mbox{Figure}~5(b)). The periphery and compute circuits of the arrays sit in the silicon right under them. A DRAM die has 2 channels of 2 pseudo-channels with 48 banks each, and its silicon is already full, so its tier takes the place of 16 of the 32 data subarrays of each bank. This band of 440 × 291~µm holds 7 × 6 RRAM tiles, each an array with its periphery, which form one cluster (\mbox{Figure}~5(c)). The DRAM-die tiers add 15.8~GiB of RRAM and remove 12.0~GiB of DRAM. On the Base die, the 16 channels hold 22 × 103 arrays each, in clusters of 8 × 8, which take about 60\% of the 83~mm\textsuperscript{2} and hold 22.1~GiB (\mbox{Figure}~5(c)). A stack thus holds 37.9~GiB of RRAM and 12~GiB of DRAM. The DRAM holds the weights and the newest KV group of each request (at most 128 tokens), and the RRAM the other KV and the routed experts of MoE models (§6).

The RRAM tiers are more than added storage. Their cells take no silicon, a read needs neither restore nor refresh, and an array reads a block of h rows at once, where a DRAM subarray opens one row. RRAM lacks endurance, so the DRAM keeps all data written often, the activations, the prefill buffers and the newest KV, and the stack stays a general read-write memory, as in SHyLA~\cite{shyla}.

\begin{figure*}[t]
\centering
\includegraphics[width=\textwidth]{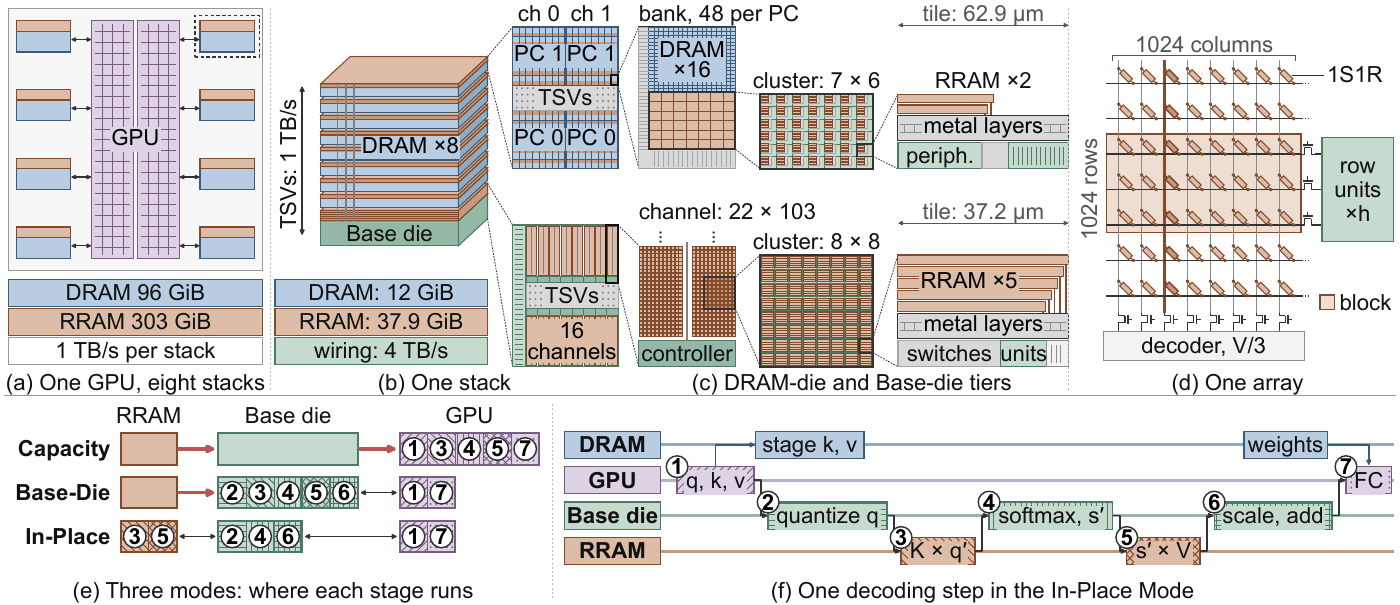}
\Description{System overview, from one GPU down to one array; the floorplans of (b) and the clusters of (c) are to scale (ch: channel, PC: pseudo-channel).}
\caption{System overview, from one GPU down to one array; the floorplans of (b) and the clusters of (c) are to scale (ch: channel, PC: pseudo-channel). In (e), numbers mark where the stages of (f) run.}
\label{fig:5}
\end{figure*}

An array is a crossbar of 1024 rows whose n layers share one periphery (\mbox{Figure}~5(d)). K is stored by rows, a row holding the 128 INT8 values of one token in one head, and V is stored transposed, a row holding 128 tokens of one dimension. In each slot, every row of a block of h rows reads its bit in one column at once. The voltage drop on the lines sets h = 32 on the Base-die tier and h = 16 on the DRAM-die tier. The array size and the KV mapping follow REPA~\cite{repa}, and the current limit follows RACER~\cite{racer}.

The RRAM tiers can be used in three ways (\mbox{Figure}~5(e)). The \textbf{Capacity Mode} sends the KV read out to the GPU (1~TB/s per stack). The \textbf{Base-Die Mode} sends it to shared MAC units on the Base die (32,500 per stack), where each read serves G query heads. Bits from the Base-die tier travel on its wiring (4~TB/s), and those from the DRAM-die tiers on the TSVs (1~TB/s). The \textbf{In-Place Mode} completes both matrix-vector products in the MAC units of the clusters (§5). The Base die then only computes the softmax over the scores of a head, which are spread over the dies~\cite{attacc}, and adds the partial sums of the token groups, so only 7 bytes per query head move between the arrays and the Base die.

\mbox{Figure}~5(f) follows one step in the In-Place Mode. \ding{172} The GPU generates q, k and v, and k and v go to DRAM. \ding{173} The Base die quantizes q to 8-bit q$'$ and sends it to the arrays that hold K. \ding{174} The arrays compute the scores block by block. \ding{175} The Base die computes softmax and quantizes s to 8-bit s$'$. \ding{176} The arrays that hold V compute partial sums over their tokens. \ding{177} The Base die scales and adds them, and the GPU merges the result with its own attention over the newest tokens. \ding{178} The GPU computes the FC layers. Once 128 new tokens have accumulated, the group is quantized and written into free RRAM blocks while the arrays are idle (§6).

Above 85~°C, DRAM doubles its refresh rate~\cite{jesd238}, so we keep the hottest DRAM point at or below 85~°C. By the thermal model (§7), this holds up to 34.2~W of dynamic power per stack. A standard stack read at full bandwidth reaches 84.6~°C at only 25.2~W (the IDD7 budget), because 11.4~W of it is spent along the I/O path in a small area, while power in the arrays spreads over the dies. When a system needs more than the limit, the scheduler pauses between steps, so its throughput drops to the limit divided by the demand.

\section{In-Place Computing: Where the Partial Sums Go}

All in-place computing runs on the blocks of §4. The query q is shared by all tokens of a head and, under GQA, by G query heads, so it is never written to the array. What remains is where the partial sums of the MACs go, in the array, at the row end or in the cluster (\mbox{Figure}~6, \mbox{Table}~1).

\begin{figure}[tb]
\centering
\includegraphics[width=\columnwidth]{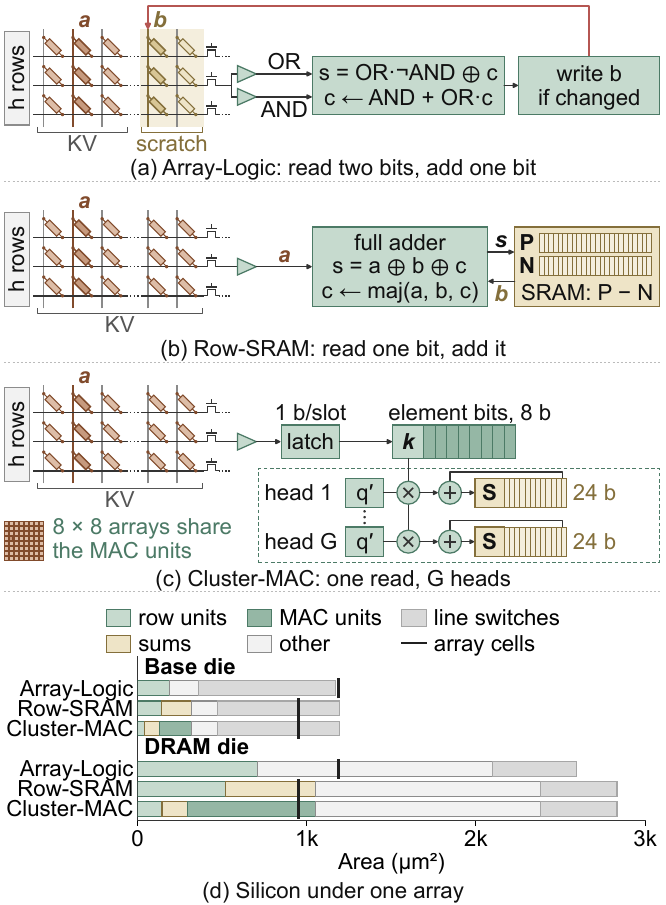}
\Description{Three placements of the partial sums, each with a block of h rows (three drawn) and the row unit of its middle row.}
\caption{Three placements of the partial sums, each with a block of h rows (three drawn) and the row unit of its middle row. (a) The sum bit is written back to the array. (b) The sum stays in SRAM at the row end. (c) Ours: the cluster's MAC units multiply the latched k with q$'$ of G query heads. (d) The silicon under one array; the line marks its cell area.}
\label{fig:6}
\end{figure}

\subsection{In the Array: Array-Logic}

Array-Logic and Row-SRAM need no multiplier, because the operand serves as the instruction. Each component of q$'$ and s$'$ is written in canonical signed digits~\cite{csd}, and for each nonzero digit, every row shifts its stored number and adds it to an accumulator, one bit per slot, 21 slots per MAC on average. Array-Logic keeps the accumulator in scratch columns and completes the MAC in the array, following REPA (\mbox{Figure}~6(a)). The sense amplifier reads the operand and accumulator bits together, two references give OR and AND~\cite{pinatubo,scouting}, and with the latched carry they give the sum bit, written back only when it changes~\cite{dcw}. This needs 11.7 write pulses per MAC, which rotating the scratch area over the row~\cite{startgap} spreads 69-fold. Each slot takes 8~ns with its two-phase write, and a row serves the query heads in turn.

\subsection{At the Row End: Row-SRAM}

Row-SRAM keeps the accumulator in 2 × 24-bit SRAM at each row end (\mbox{Figure}~6(b)). A slot reads one cell, and a full adder adds its bit to the accumulator and the latched carry, so a cell is written only when its KV is stored. It needs 21 slots per MAC, and each query head reads K again, so it reads 2.6× (MHA) to 42× (GQA-16) as often as Cluster-MAC.

\subsection{In the Cluster: Cluster-MAC}

Cluster-MAC reads each element once (\mbox{Figure}~6(c)). The row unit holds only a comparator and a latch, and a cluster of neighbouring arrays, 8 × 8 on the Base die and the 7 × 6 of a bank on a DRAM die, shares MAC units in the silicon under them. The 8 bits of an element are read in 8 slots into the element bits of its row. A MAC unit multiplies the element with the matching component of q$'$ for each of the G query heads and adds the products to G partial sums of 24 bits, kept with the element bits in 6T SRAM~\cite{intel14,intel45}. One read serves G query heads, and each MAC costs 8/G slots.

The MAC unit is an 8 × 8 signed multiplier, a 24-bit adder and the registers of the partial sums. Synthesized with Yosys~\cite{yosys} to the Nangate 45~nm library~\cite{nangate}, it takes 311 cells and 818~µm\textsuperscript{2}, and gate-level simulation gives 2.0~pJ per MAC. We use these numbers for logic in the DRAM process~\cite{duplex} and scale them to 14~nm for the Base die~\cite{neurosim3d}, which gives 158~µm\textsuperscript{2} and 0.37~pJ at a 1~ns clock. At G = 8, the silicon under the arrays fits 76.4 units per cluster on the Base-die tier and 27.0 on the DRAM-die tier. A cluster must compute every element of its A arrays with G query heads, so the attention time is at least 2L·A·h·128·G·t/u for u units per cluster and a MAC time t. The units, not the reads, set this bound, so Cluster-MAC tolerates slow reads, while the bound grows with G. On the Base-die tier, Cluster-MAC meets C1 at every G. On the DRAM-die tier, at 2.68~pJ per MAC, it meets C1 only up to G = 13, and on Qwen3-235B (G = 16) this tier holds data with less reuse (§6).

\mbox{Table}~1 compares the three placements per MAC. None adds die area, because only the number of arrays that fit changes (\mbox{Figure}~6(d)). Cluster-MAC needs the fewest slots, no writes and the smallest row circuit, so RIHA uses it.

\begin{table}[tb]
\caption{The three placements per MAC (Cluster-MAC is ours). Energy at G = 8 on the Base-die / DRAM-die tier; row circuit at 45~nm; RRAM per stack in the same die area.}
\label{tab:1}
\footnotesize
\setlength{\tabcolsep}{3pt}
\begin{tabular}{@{}>{\raggedright\arraybackslash}p{\dimexpr 0.2350\linewidth-1.500\tabcolsep\relax}>{\raggedright\arraybackslash}p{\dimexpr 0.2400\linewidth-1.500\tabcolsep\relax}>{\raggedright\arraybackslash}p{\dimexpr 0.2850\linewidth-1.500\tabcolsep\relax}>{\raggedright\arraybackslash}p{\dimexpr 0.2400\linewidth-1.500\tabcolsep\relax}@{}}
\toprule
 & \textbf{Array-Logic} & \textbf{Row-SRAM} & \textbf{Cluster-MAC} \\
\midrule
Partial sums & In the array & Row-end SRAM & In the cluster \\
Read slots & 21.2 × 8~ns & 21.0 × 2~ns & 8/G × 2~ns \\
Array writes & 11.7 pulses & None & None \\
Energy (pJ) & 1.36 / 2.81 & 0.75 / 2.49 & 0.62 / 2.68 \\
Row circuit & 27.4~µm\textsuperscript{2} & 21.0~µm\textsuperscript{2} + 48 b SRAM & 4.5~µm\textsuperscript{2} \\
RRAM per stack & 40.5~GiB & 37.9~GiB & 37.9~GiB \\
\bottomrule
\end{tabular}
\end{table}

\section{Hardware/Software Interface and Runtime}

\subsection{Six Commands}

RIHA keeps the GPU unchanged and drives the tiers through the memory interface of each stack. A stack exposes an operand buffer, a command queue and a result area in its address space, and the sequencer of each channel on the Base die executes six commands (\mbox{Figure}~7(a)). In every step, OPERAND starts a layer, and MIGRATE hands over a full token group. The other four form the step program of a layer, which the GPU loads once: MAC for the K stage, SOFTMAX, MAC for the V stage, REDUCE and RESULT. An expert layer runs it with the gate and up projections as K and the down projection as V. For every layer, the GPU writes q, or the token inputs of an expert layer, with the slice it needs of the block table, which maps each token group of every (request, KV head) pair to its arrays and stays in the GPU's DRAM (10.3–25.1~MB). The Base die writes the result with a sequence number, which the GPU polls. A layer thus costs two memory round trips of 0.6~µs, to load operands and to see the result, twice the latency measured on a Hopper GPU~\cite{luo24}, plus 0.3~µs to post the result, or 0.131–0.376~ms per step. The SRAM for operands, table slices and s$'$ takes 1.58–2.77~mm\textsuperscript{2} of the Base die.

\begin{figure}[tb]
\centering
\includegraphics[width=\columnwidth]{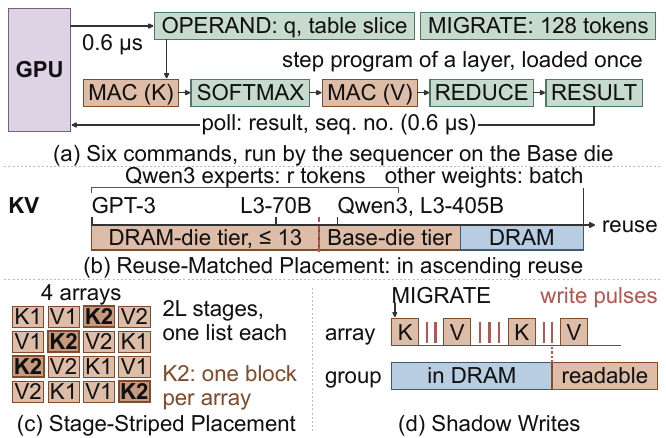}
\Description{Interface and runtime.}
\caption{Interface and runtime. (a) OPERAND starts the step program of a layer, and the GPU polls the result. (b) Data fill the tiers in ascending reuse (log scale), the Base-die tier until it is full. (c) Each array holds at most one block of each stage. (d) Single write pulses while the array is idle.}
\label{fig:7}
\end{figure}

\subsection{Data Placement}

Reuse-Matched Placement fills the tiers with the read-only data used least per read (\mbox{Figure}~7(b)). The reuse of a datum is the number of MACs one read of it serves, G for an element of K or V, the r tokens routed to an expert for its weights, and the whole batch for every other weight. By C1, in-place computing pays off up to a reuse of 13 on the DRAM-die tier and at any reuse on the Base-die tier (§5.3). The runtime fills the DRAM-die tier and then the Base-die tier in ascending order of reuse, each up to its limit, and leaves the rest in DRAM, where the GPU computes on it in parallel. Experts are placed by their routing frequency, profiled on prompts as in Stratum~\cite{stratum}. On Qwen3-235B, the DRAM-die tier takes 90\%–100\% of the experts, the Base-die tier up to the next 6\% ahead of the KV cache (G = 16), and at most 4\% stay in DRAM. An expert block holds h outputs of the same 128 inputs, so the cluster units serve its r tokens as they serve G query heads. The groups of a (request, KV head) pair fill 1.1–2.6 channels on average, and the K or V blocks of a group sit at the same read position of 128/h neighbouring clusters, so one broadcast of q$'$ or s$'$ serves them all.

Stage-Striped Placement chooses the array of each block (\mbox{Figure}~7(c)). A model has 2L stages, K and V of every layer, and each stage has a free list with at most one block of every array, so an array computes at most one block per stage. This needs n $\leq$ 2L·h/1024 layers (5–6 on the Base die, 2.5–3 on the DRAM dies); our 5 and 2 layers meet this layer bound.

\subsection{Write Scheduling}

Shadow Writes decide when a full group of 128 tokens is written (\mbox{Figure}~7(d)). With MIGRATE, the GPU hands a group to the Base die, which quantizes it and takes free blocks from the stage lists. RIHA cuts the writes into single pulses issued only while the arrays are idle, instead of holding up the next stage. A block becomes readable once its last row is written, and until then, its tokens stay in DRAM, where the GPU computes their attention anyway. The blocks of a finished request return to their lists, so every cell is written once per request that its block serves.

\section{Methodology}

A bit-level model runs Array-Logic and Row-SRAM and counts the slots and writes per MAC. The periphery uses the component models of NeuroSim~\cite{neurosim3d}, and the DRAM floorplan comes from an HBM2 chip~\cite{foldedbanks}. The system model extends the AttAcc simulator~\cite{attacc} with GQA, MoE, the B200 and HBM3E, the RRAM tiers, every compared system and the interface of §6. At G = 1, it matches the original simulator, and Ramulator 2~\cite{ramulator2} confirms its attention stage times within 1\% at the six points of the two dense models. A functional model executes the six commands for 10 requests over 296 steps with 200 migrations, and its attention outputs match a central INT8 computation to within 10\textsuperscript{$-$15}. A 3D finite-volume thermal model solves the temperature of every die with a liquid cold plate (20 mK/W, 35~°C coolant) and the GPU at 843~W. It runs about 4~K hotter than HotSpot~\cite{hotspot}, so the power limit is conservative.

The platform is a B200 (4.5 PFLOPS of dense FP8, 1000~W) with eight HBM3E stacks (§2.2), and \mbox{Table}~3 repeats the evaluation on three other platforms. \mbox{Table}~2 lists the models, one per attention structure. We evaluate GPT-3 175B at 8K, 16K and 32K and the other two at 32K, 64K and 128K. GPT-3 175B runs on two GPUs with tensor parallelism, and Qwen3-235B with expert parallelism, data-parallel attention and the routing frequencies of OLMoE-1B-7B~\cite{olmoe} on six MMLU topics, profiled on half of the prompts and run on the rest.

\begin{table}[tb]
\caption{Models: query / KV heads, weights per GPU and KV per token in 8 bits. Qwen3-235B uses 8 of 128 experts.}
\label{tab:2}
\footnotesize
\setlength{\tabcolsep}{3pt}
\begin{tabular}{@{}>{\raggedright\arraybackslash}p{\dimexpr 0.2350\linewidth-1.714\tabcolsep\relax}>{\raggedright\arraybackslash}p{\dimexpr 0.1250\linewidth-1.714\tabcolsep\relax}>{\raggedright\arraybackslash}p{\dimexpr 0.1200\linewidth-1.714\tabcolsep\relax}>{\raggedright\arraybackslash}p{\dimexpr 0.0650\linewidth-1.714\tabcolsep\relax}>{\raggedright\arraybackslash}p{\dimexpr 0.1100\linewidth-1.714\tabcolsep\relax}>{\raggedright\arraybackslash}p{\dimexpr 0.1850\linewidth-1.714\tabcolsep\relax}>{\raggedright\arraybackslash}p{\dimexpr 0.1600\linewidth-1.714\tabcolsep\relax}@{}}
\toprule
\textbf{Model} & \textbf{Layers} & \textbf{Heads} & \textbf{G} & \textbf{GPUs} & \textbf{Weights} & \textbf{KV} \\
\midrule
GPT-3 175B & 96 & 96 / 96 & 1 & 2 & 81.3~GiB & 2.25~MiB \\
Llama-3-70B & 80 & 64 / 8 & 8 & 1 & 65.7~GiB & 160~KiB \\
Qwen3-235B & 94 & 64 / 4 & 16 & 2 & 113.2~GiB & 94~KiB \\
\bottomrule
\end{tabular}
\end{table}

We use two device sets. The ideal set follows the 1S1R crossbar that RACER~\cite{racer} projects for scaled ReRAM (30~nm pitch, 500~k$\Omega$ and 50~M$\Omega$, writes of 3~ns at 1.5~V and 3~µA), with the 1~ns cell operations of REPA, FloatPIM and MAGIC~\cite{repa,floatpim,magic}. We take a 2~ns read, twice our circuit estimate. The fab-backed set takes the 40~nm pitch of a fabricated crosspoint memory~\cite{kim18}, the 10~ns switching of an OTS selector~\cite{cheng18} and the 100~ns write of a 1S1R ReRAM~\cite{yasuda17}. The selector thresholds spread as in a 512 kbit array~\cite{burr12}, so reads and writes use V/3 biasing~\cite{xu15}. In ngspice, a Monte Carlo simulation of a block read gives a bit error rate per read of at most 1.2×10\textsuperscript{$-$12} at 95~°C, and in a write at the far end of a row, each element gets at least 1.44~V of its 1.5~V, and no half-selected cell more than 0.6~V. 1R reads far less reliably (9×10\textsuperscript{$-$4}), and 1T1R reaches only 0.74–0.79× the throughput of 1S1R, because every layer needs its own word lines. We consider two endurance levels, the 10\textsuperscript{7} demonstrated for arrays with write verification~\cite{kawahara13} and the 10\textsuperscript{12} of the best single device~\cite{natmat11}.

We compare RIHA with the B200 and three designs that, like RIHA, keep the GPU and the DRAM cells. AttAcc follows its paper and public simulator under the IDD7 budget. Duplex uses its Logic-PIM and public simulator~\cite{llmsim}, with the experts on the GPU or the Logic-PIM, whichever is faster. REPA is not public, so we rebuild it from its paper with every choice in its favour, matching its area, power and attention energy within 3\% on the 7B and 13B models. REPA has eight devices (256~GiB) per GPU, whose stack sites we do not count, and keeps the 688 steps of its FP16 MAC on 8-bit KV. For equal capacity, we also run the B200 and Duplex on HBM3E stacks of 16 dies (48~GiB) with hybrid bonding, which the thermal model allows 43.3~W. At each point, RIHA uses the faster of the In-Place and Base-Die Modes, and a system that computes in the stack runs two sub-batches at once, one on the GPU and one in the stack~\cite{neupims,repa}, when this shortens the step by 5\% or more. We report the decoding throughput per GPU at a TPOT of at most 50~ms, as in AttAcc and Splitwise~\cite{splitwise}, and the energy per token.

For the request traces of §8.4, a serving model with continuous batching replays the first 3000 requests of each stream. Prefill runs on the GPU in every system, and for RIHA, the model adds the time to write the new KV with 400~ns pulses. The cached prefix of a request keeps its KV, and each decoding step takes the time of the system model at the current batch and mean context. We will release the models, the RTL of the MAC unit and the scripts of every figure and table.

\section{Evaluation}

\subsection{Decoding Throughput and Energy}

\begin{figure*}[t]
\centering
\includegraphics[width=\textwidth]{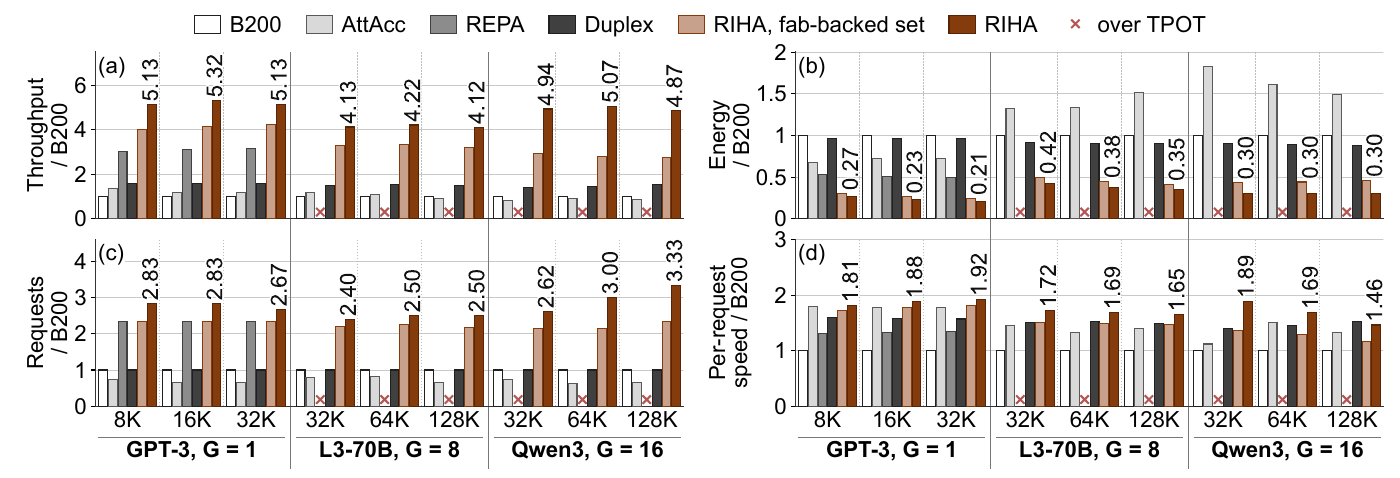}
\Description{Decoding relative to the B200, at the batch of highest throughput within a TPOT of 50~ms.}
\caption{Decoding relative to the B200, at the batch of highest throughput within a TPOT of 50~ms. (a) Throughput, (b) energy per token, (c) batch, (d) speed per request. ×: over 50~ms.}
\label{fig:8}
\end{figure*}

At all nine points, RIHA achieves 4.12–5.32× the throughput of the B200 (\mbox{Figure}~8(a)), always in place, because it crosses both walls of §3.1. Past the capacity wall, the batch grows from 3 to 8 requests for GPT-3 175B at 32K, from 6 to 15 for Llama-3-70B at 128K and from 12 to 40 for Qwen3-235B at 128K (\mbox{Figure}~8(c)). The added arrays compute on the KV they hold, so these requests do not meet the bandwidth wall, and each decodes 1.5–1.9× as fast (\mbox{Figure}~8(d)). RIHA outperforms every compared design at every point, the closest by 1.63–1.71× (REPA on GPT-3 175B) and 2.73–3.54× (Duplex on the two GQA models), and needs 21\%–42\% of the B200's energy per token (\mbox{Figure}~8(b)), 0.96 J against 4.58 J on GPT-3 175B at 32K. With the fab-backed set, a stack holds 43.0~GiB and a read takes 10~ns, and RIHA reaches 2.74–4.24× (light bars), with the Base-Die Mode faster on Qwen3-235B.

More DRAM dies, as in 16-high stacks (48~GiB), cross only the capacity wall: the B200 reaches 1.15–1.33× (§3.1), and Duplex, with a higher power limit, 2.28–3.18×. RIHA, with eight DRAM dies, reaches 1.55–2.03× that of this Duplex, and 0.93–1.62× with the fab-backed set.

The gain holds on other GPUs (\mbox{Table}~3). We rerun every step, thermal model included, on an H100~\cite{h100} with five 12-high HBM4 stacks of 2.05~TB/s~\cite{jedechbm4} as in NOVA~\cite{nova}, on an A100 with the same stacks and on Rubin~\cite{rubin} with eight of 2.4~TB/s. RIHA reaches 2.30–4.63× the throughput of the GPU and 1.42–3.16× that of Duplex. The gain grows with the time to read a whole stack, which in-place computing saves in every step, 25.8~ms on the B200, 18.9~ms on the H100 and the A100, and 16.1~ms on Rubin, where RIHA reaches 1.42–2.42× that of Duplex.

\begin{table}[tb]
\caption{Throughput relative to each GPU over the nine points. All systems use these stacks; RIHA adds RRAM tiers.}
\label{tab:3}
\footnotesize
\setlength{\tabcolsep}{3pt}
\begin{tabular}{@{}>{\raggedright\arraybackslash}p{\dimexpr 0.1300\linewidth-1.600\tabcolsep\relax}>{\raggedright\arraybackslash}p{\dimexpr 0.3000\linewidth-1.600\tabcolsep\relax}>{\raggedright\arraybackslash}p{\dimexpr 0.1900\linewidth-1.600\tabcolsep\relax}>{\raggedright\arraybackslash}p{\dimexpr 0.1900\linewidth-1.600\tabcolsep\relax}>{\raggedright\arraybackslash}p{\dimexpr 0.1900\linewidth-1.600\tabcolsep\relax}@{}}
\toprule
\textbf{GPU} & \textbf{Stacks} & \textbf{RIHA} & \textbf{Duplex} & \textbf{RIHA, fab-backed} \\
\midrule
B200 & 8 × 24~GiB HBM3E & 4.12–5.32 & 1.40–1.59 & 2.74–4.24 \\
H100 & 5 × 36~GiB HBM4 & 3.15–4.63 & 1.35–1.59 & 2.15–3.61 \\
A100 & 5 × 36~GiB HBM4 & 2.43–4.43 & 1.35–1.55 & 2.10–3.46 \\
Rubin & 8 × 36~GiB HBM4 & 2.30–4.16 & 1.51–1.73 & 1.81–3.44 \\
\bottomrule
\end{tabular}
\end{table}

Beyond the nine points, both systems stay at their capacity walls, so their throughput halves with every doubling of the context, and RIHA keeps 4.0–6.4× that of the B200 (\mbox{Figure}~9(a)) until the B200 cannot hold a request (from 128K on GPT-3 175B, 1M on the others). RIHA holds requests of 282K, 2130K and 2887K tokens, 2.6–3.4× as long, decodes 28–68 tokens/s per GPU at 256K or 2M, and delivers 1.66–2.11× the throughput of twice as many B200 GPUs.

\subsection{Where the Gain Comes From}

Capacity alone crosses only the capacity wall, and the Base-Die Mode gains less than the In-Place Mode (\mbox{Figure}~9(a)). All three uses hold the same data as RIHA (§6.2). The Capacity Mode reaches only 1.15–1.33× at the nine points, because it reads all of it to the GPU and meets the bandwidth wall. On GPT-3 175B at 32K, attention then takes 29.1~ms of a 45.6~ms step (\mbox{Figure}~9(c)). The Base-Die Mode moves every bit read over the Base-die wiring or the TSVs, so its attention takes 16.1~ms against 0.9~ms in place. The In-Place Mode is 85\%–90\% faster on GPT-3 175B, 44\%–46\% on Llama-3-70B and 30\%–50\% on Qwen3-235B, at 50\%–84\% of its energy per token. Both tiers contribute (\mbox{Figure}~9(b)). At the longest contexts, the Base-die tier alone gives 3.24×, 3.34× and 2.95×, and the DRAM-die tier alone 1.93×, 2.10× and 1.49×.

\begin{figure}[tb]
\centering
\includegraphics[width=\columnwidth]{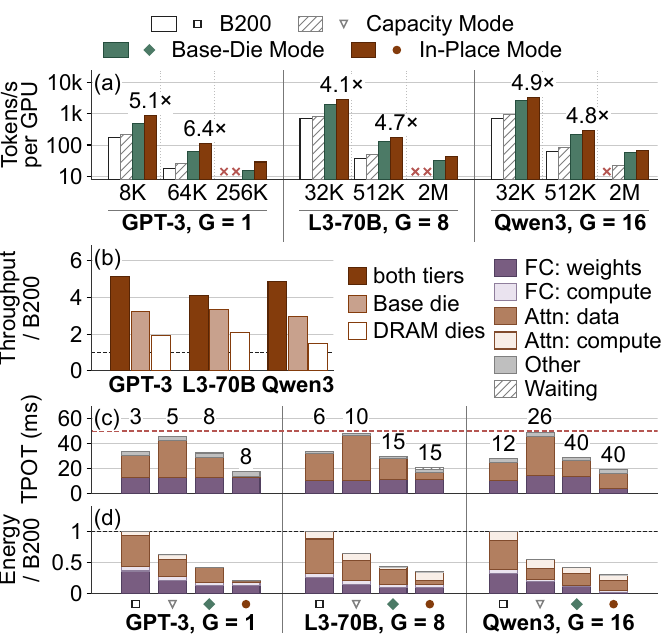}
\Description{Where the gain comes from.}
\caption{Where the gain comes from. (a) Throughput up to the longest context RIHA holds, with RIHA's gain over the B200 above each group (×: no request fits). (b) In-Place Mode on one or both tiers. (c) Time and (d) energy per token at the longest of the nine points, with the batch on each bar.}
\label{fig:9}
\end{figure}

Each mechanism of §6 adds throughput. Without Reuse-Matched Placement, RIHA loses up to 6\% on the dense models, and the DRAM no longer holds Qwen3-235B's weights. With one free list instead of Stage-Striped Placement, a stage takes 1.3–7.5× as long, and RIHA loses 2\%–21\%. With 400~ns pulses, writing each group on arrival costs 4\%–30\%, while Shadow Writes cost nothing. The interface costs at most 1.7\%, and 4.4\% at four times the memory latency.

\subsection{Placements of the Partial Sums}

\mbox{Figures}~10 and 11 compare the three placements of §5 and the Base-Die Mode, all with the data of §6.2 in the tiers. Array-Logic serves the query heads of a row in turn. On Llama-3-70B at 128K, its attention takes 34.6~ms of a 47.7~ms step against 6.0~ms for Cluster-MAC (\mbox{Figure}~10(c)), so it reaches only 2.02–2.11×, and on Qwen3-235B (G = 16), its attention alone takes 80.8~ms. For five years on GPT-3 175B and Llama-3-70B, its writes need an endurance of 1.3×10\textsuperscript{10}–4.6×10\textsuperscript{10} (\mbox{Figure}~11(a)), three orders of magnitude above the 10\textsuperscript{7} of arrays~\cite{kawahara13}, and pure-NOR FP16 MACs as in REPA would need 1.2×10\textsuperscript{12}–4.5×10\textsuperscript{12}. In Row-SRAM and Cluster-MAC, a cell is written once per request that its block serves. RIHA needs 7.5×10\textsuperscript{6}–8.7×10\textsuperscript{6} when every request ends at the longest context after 1024 output tokens, 3.0×10\textsuperscript{7}–3.5×10\textsuperscript{7} after 256 tokens, and at most 1.1×10\textsuperscript{7} on the public traces of §8.4, the same order as the 10\textsuperscript{7} of arrays.

\begin{figure}[tb]
\centering
\includegraphics[width=\columnwidth]{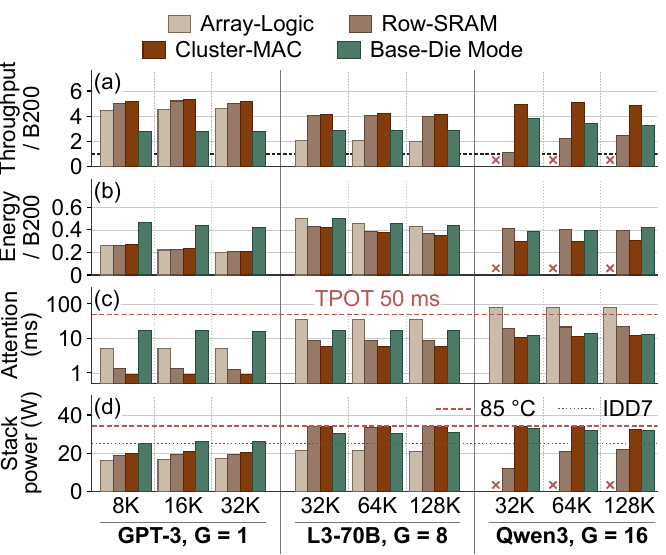}
\Description{The three placements and the Base-Die Mode at the nine points, relative to the B200.}
\caption{The three placements and the Base-Die Mode at the nine points, relative to the B200. ×: infeasible.}
\label{fig:10}
\end{figure}

Row-SRAM depends on the read time (\mbox{Figure}~11(b)). On Llama-3-70B at 128K, it drops from 4.12× at a 1~ns read to 2.61× at 5~ns and is infeasible from 10~ns. Cluster-MAC reads each element once for all query heads, so it keeps 4.1× up to 5~ns, as the power limit binds first, and 3.91× at 10~ns and 1.97× at 50~ns, while the Base-Die Mode keeps 2.86× and is faster from 20~ns on. At our 2~ns read, Cluster-MAC is 2\%–3\% faster on the dense models. On Qwen3-235B, Row-SRAM reaches only 1.12–2.50×, because it reads an expert block again for every token routed to it. Each element that Cluster-MAC reads feeds G MACs, so the power limit slows it as G grows, and from G = 16 on, the Base-Die Mode is faster on Llama-3-70B (\mbox{Figure}~11(c)), 3.00× against 2.75× at G = 16. Qwen3-235B (G = 16) still runs faster in place, because its experts take 4.6–6.0~ms per step there against 13.5–14.8~ms in the Base-Die Mode. In energy, the Base-Die Mode overtakes Cluster-MAC on the Base-die tier only above G = 36 (\mbox{Figure}~11(d)). Both read-only placements use similar energy and run near the 34.2~W stack limit on Llama-3-70B (\mbox{Figure}~10(b)(d)). We choose Cluster-MAC because it keeps its speed when reads are slow and reuse is high.

\begin{figure}[tb]
\centering
\includegraphics[width=\columnwidth]{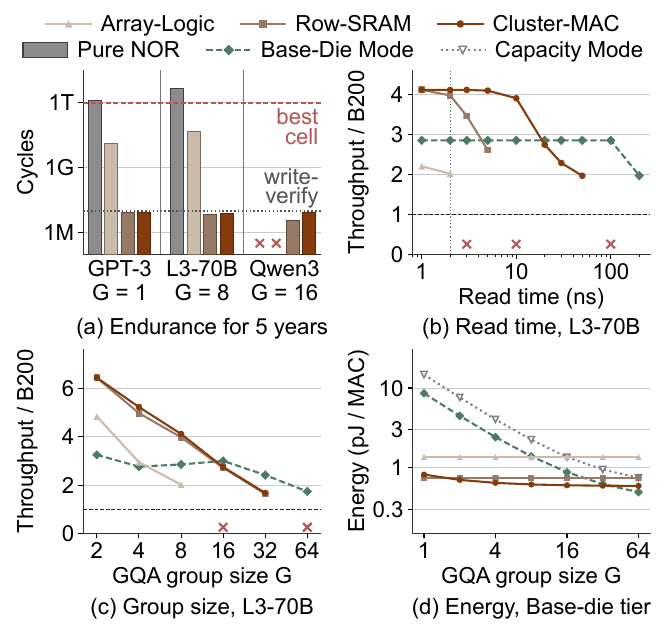}
\Description{Trade-offs of the placements.}
\caption{Trade-offs of the placements. ×: infeasible.}
\label{fig:11}
\end{figure}

\subsection{Trace-Driven Serving}

The nine points assume that every request reaches the longest context, while prefill, which runs on the GPU in every system, shrinks the gain per request. If every request brings a new prompt, RIHA reaches 3.25×, 1.40× and 1.43× the throughput of the B200, and if 90\% of each context is cached from earlier turns, 4.74×, 2.53× and 2.54×. On the 739 agentic coding sessions of kv-cache-tester~\cite{kvct} (median inputs of 84K tokens, 96\% cached), RIHA serves 5.72×, 2.86× and 2.75× the throughput of the B200 at 23\%–65\% of its energy per token, against 1.42–1.48× for Duplex. The three traces of Mooncake~\cite{mooncake} have median inputs of only 6.3K–7.8K tokens, so prefill takes 56\%–94\% of the time, and the gain shrinks to 1.11–2.83×, still above Duplex. With the fab-backed set, RIHA serves 2.13–4.22× and 1.09–2.50×.

\subsection{Power Limit and Temperature}

At the longest contexts, only RIHA on Llama-3-70B reaches the stack power limit, at a duty cycle of 93\% (\mbox{Figure}~12(a)). Under the tighter IDD7 budget of AttAcc (25.2~W), RIHA still reaches 5.13×, 3.02× and 4.47×, and if the DRAM may reach 95~°C (44.9~W per stack), Llama-3-70B rises to 4.63× (\mbox{Figure}~12(b)). When all arrays compute without pause, the scheduler paces each stack by its hottest DRAM point, which stays at or below 84.8~°C (\mbox{Figure}~12(c)). At the limit, the eight stacks differ by at most 1.7~K (\mbox{Figure}~12(d)).

\begin{figure}[tb]
\centering
\includegraphics[width=\columnwidth]{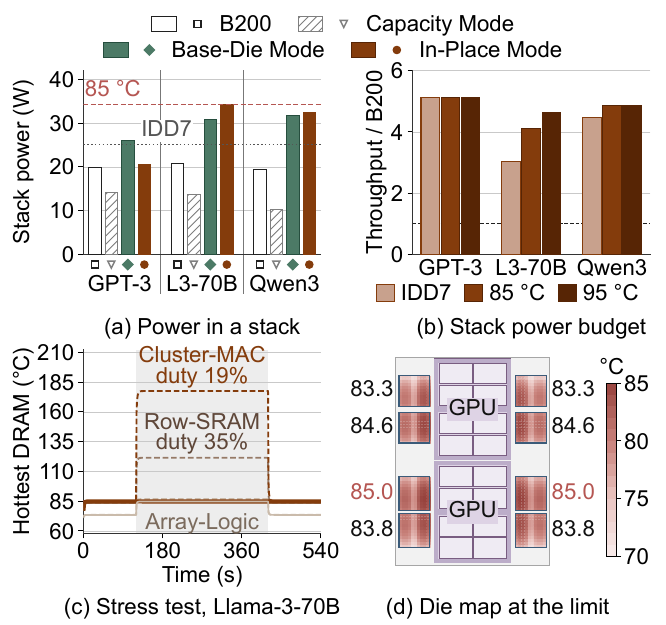}
\Description{Power and temperature, longest context.}
\caption{Power and temperature, longest context. In (c), all arrays of Llama-3-70B compute from 120~s to 420~s, duty-cycled (solid) or not; in (d), every stack is at the limit.}
\label{fig:12}
\end{figure}

\subsection{Design-Space Exploration}

Configuring the RRAM tiers splits the area of the HBM dies between capacity and compute. Following SHyLA~\cite{shyla}, we sweep four choices (\mbox{Figure}~13): the subarrays of a bank given to RRAM on each DRAM die (4–19 of 32, or none), the RRAM layers on the DRAM dies (1–4) and on the Base die (0–8), the arrays of a cluster (2–512) and its MAC units. A cluster on a DRAM die is whole columns of the band of its bank, at most the band (7 × 6 arrays at 16 subarrays, §4), so clusters of 64 arrays or more differ only on the Base die, up to 16 × 32. The MAC units of a cluster are ×1 when they fill the silicon under its arrays (§5.3); ×2 and ×4 have two and four times as many, and the added units take the place of arrays, so a stack holds 30.2 or 20.4~GiB of RRAM instead of 37.9~GiB. With two splits of the KV in the Base-Die Mode, this gives 25704 configurations. At each of the nine points, a configuration takes its fastest use and batch, and its score is the geometric mean of its throughput relative to the B200.

Without DRAM-die layers, more than 5 Base-die layers add little (\mbox{Figure}~13(a), 3.30× at 8 against 3.16× at 5), and with two they lose up to 11\%, because an array then computes two blocks of a stage in turn (§6.2). On the DRAM dies, the first layer adds 37\% and the second 9.5\%, while a third adds 2.9\% and a fourth loses 3.5\%. Each subarray given to RRAM takes 0.75~GiB of DRAM per stack, which must keep the weights, 10.2~GiB for GPT-3 175B (\mbox{Figure}~13(b)). The throughput rises up to 16 subarrays, from 3.61× at 4 and 4.19× at 10 to 4.75×. At 17, GPT-3 175B holds fewer requests at 8K (4.69×), at 18 its batch is capped at 9 (3.64×), and from 19 on its weights no longer fit, while Llama-3-70B fits up to 21 and Qwen3-235B up to 30. Within the layer bound, our design is the fastest of the 4347 hardware configurations (4.75×); beyond it, the best (15 subarrays, clusters of 16) gains only 4.5\% for two more layers per DRAM die.

Clusters of 64 arrays are the best size (\mbox{Figure}~13(c)). The open partial sums of a block take the same silicon in a cluster of any size, so small clusters hold few units per array. At G = 16, clusters of 2 and 4 arrays hold none, so Qwen3-235B no longer fits, and on the Base die, clusters of 8 hold 0.62 per array against 1.64 in clusters of 64. Larger clusters hold slightly more but carry each bit farther, and the energy this costs slows them at the power limit: clusters of 128–512 arrays reach 4.74×, up to 0.3\% below 64. On a DRAM die, a cluster reads its expert blocks in turn, as many at a time as its attention keeps open. One of 32 arrays (5 × 6) holds 1.7× the blocks of one of 16 (3 × 6) and also reads one at a time, so the score drops to 4.61×, while the whole band holds 2.3× the blocks and reads two at a time. With ×2, only Qwen3-235B gains (5.26×), as GPT-3 175B and Llama-3-70B lose capacity (4.21× and 3.91×), and ×4 reaches 3.30×. With the fab-backed set, a 10~ns read makes a cluster keep several blocks open at once, so more MAC silicon pays off (\mbox{Figure}~13(d)): ×2 reaches 3.59× at our subarrays, 15\% above the design point, and 3.67× with 17 subarrays and clusters of 32, the best within the layer bound. With ×1, clusters of 16 or 32 reach 3.24× there, as the whole band reads its expert blocks in more rounds.

\begin{figure}[tb]
\centering
\includegraphics[width=\columnwidth]{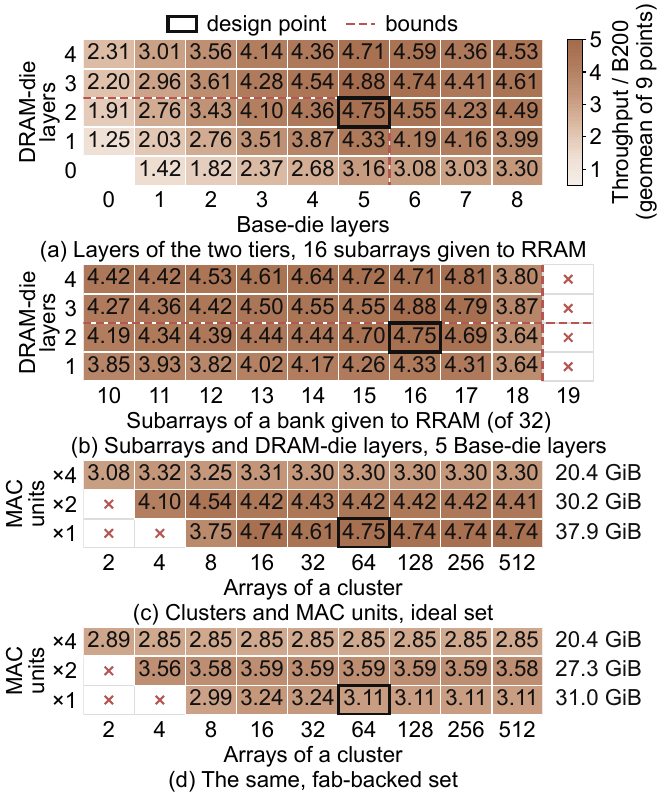}
\Description{Design space: throughput relative to the B200, geometric mean of the nine points; (a)–(c) with the ideal set, (d) with the fab-backed set; (a) and (b) with clusters of 64 arrays and ×1 MAC units, (c) and (d) at 16 subarrays and (5, 2) layers.}
\caption{Design space: throughput relative to the B200, geometric mean of the nine points; (a)–(c) with the ideal set, (d) with the fab-backed set; (a) and (b) with clusters of 64 arrays and ×1 MAC units, (c) and (d) at 16 subarrays and (5, 2) layers. ×: a model does not fit. Heavy box: ours.}
\label{fig:13}
\end{figure}

\subsection{Accuracy}

All three placements compute the same integer dot product, so their accuracy is equal. We emulate the arithmetic of RIHA bit by bit (INT8 KV with group-wise scales, 8-bit q$'$ and s$'$, 24-bit partial sums) and pose 90 long-context questions in the style of RULER~\cite{ruler} at 32K, 64K and 128K tokens to Llama-3.1-8B-Instruct~\cite{llama3} (G = 4). Unquantized KV answers 80.0\% of them, FP8 KV 81.1\% and our arithmetic 80.0\%. Bit errors at a rate of 10\textsuperscript{$-$6}, nearly a million times the worst rate of our arrays, still give 81.1\%, and only 10\textsuperscript{$-$4} breaks the model. With the routed experts of OLMoE-1B-7B~\cite{olmoe} computed in INT8 as in the tiers, the accuracy on 1000 MMLU~\cite{mmlu} questions stays at 47.4\%, and bit errors up to 10\textsuperscript{$-$4} change it by less than one point.

\section{Discussion}

RIHA adds process steps, but no stack site, die or stack height. On the logic-process Base die (§2.2), the RRAM layers sit above the top metal. A BEOL RRAM needs one extra mask in a 28~nm logic process~\cite{lv17}, crosspoint layers with a threshold-switching selector can be stacked above CMOS~\cite{fast}, and a 22~nm FinFET RRAM macro forms its cells once at test~\cite{jain19}. With the selector spread of §7, 1.7×10\textsuperscript{$-$7} of the cells fall outside the V/3 read window, which 8 spare columns per array repair, and the arrays need no ECC (§7, §8.7). On a DRAM die, a cell of one 1S1R layer (900~nm\textsuperscript{2}) is about the size of a 1b DRAM cell (\textasciitilde{}940~nm\textsuperscript{2}), so RRAM gains its density from its layers, and at a 10~nm DRAM node, the 16 subarrays would hold 7.5~MiB of RRAM instead of 8.0~MiB of DRAM. A stack could also replace DRAM dies with logic-process dies that carry a Base-die RRAM tier.

In-place computing gains the most at small G. Under MLA~\cite{deepseekv2}, all query heads share one latent vector (G = 64–128), where in-place computing is infeasible but the Base-Die Mode reaches 1.73× at G = 64, so the same stack serves MHA, GQA and MLA. With prefill and decoding disaggregated~\cite{splitwise}, only the decoding GPUs need RIHA, and they write a prefill GPU's KV once, like a new group.

\section{Related Work}

\textbf{Computing in the stack.} PIM in the DRAM dies~\cite{attacc,neupims,hbmpim,tokenstack} and near-memory processing on the Base die~\cite{duplex,amma} decide where computing happens, while DRAM still sets the capacity. We add capacity that computes and complement them.

\textbf{Replacing the GPU or the DRAM cells.} These works change other parts of the system. CENT builds a GPU-free system from PIM devices connected by CXL~\cite{cent}, SHyLA stacks PCM and DRAM on its own compute die~\cite{shyla}, and Raptor bonds its logic die face to face to a DRAM die~\cite{raptor}. NOVA~\cite{nova} and Stratum~\cite{stratum} take their capacity from a new DRAM process, 4F\textsuperscript{2} vertical-channel cells and monolithic 3D DRAM. RIHA keeps the GPU, the stack sites and the DRAM cells and takes its capacity from the idle BEOL.

\textbf{Non-volatile capacity.} High-bandwidth flash places NAND flash in the package~\cite{hbf}. ReRAM has been integrated monolithically on top of a processor cache~\cite{taco21}, and BEOL memory has provided on-chip capacity for long-context KV~\cite{m3dbeol}, but attention runs after the read. ReXpert, CHIME and DIRC-RAG compute next to RRAM that stores rarely rewritten weights or databases~\cite{rexpert,chime,dircrag}, while our requests write their KV once and every step reads all of it.

\textbf{Bit-serial computing in memory.} C-RAM, Neural Cache and SIMDRAM process the bits of an operand serially over many rows~\cite{cram,neuralcache,simdram}. As one operand of attention is shared by all rows, one read in RIHA serves G query heads.

\textbf{Reducing or offloading KV.} Sparse attention and KV compression~\cite{h2o,quest,deepseekv2} read less KV per step, and FlexGen offloads KV to CPU memory~\cite{flexgen}. Both are orthogonal.

\section{Conclusion}

Long-context decoding of LLMs hits the capacity wall and then the bandwidth wall, and added capacity alone raises the throughput by only 1.1–1.3×. RIHA integrates RRAM monolithically in the BEOL of the HBM dies, so the added capacity computes. A cluster of arrays shares MAC units under the arrays, so the arrays are only read, and six commands drive the tiers at a cost of at most 1.7\% of the throughput. On a B200 with eight HBM3E stacks, RIHA raises the capacity per stack from 24~GiB to 50~GiB and reaches 4.1–5.3× the decoding throughput of the B200 at 21\%–42\% of its energy per token, 2.7–4.2× with the parameters of fabricated crosspoint memories and 2.3–4.6× on three other GPUs. On public request traces, a cell needs at most 1.1×10\textsuperscript{7} writes in five years, the order demonstrated for arrays.

\begin{acks}
The authors used Claude (Anthropic) to check the text for grammatical errors; for the code, it was used mainly for code review and for writing scripts. The authors checked all content and take full responsibility for it.
\end{acks}

\bibliographystyle{ACM-Reference-Format-citeorder}
\bibliography{refs}

\end{document}